# Time-Dependent EMI SE Degradation in Nickel Conductive Paints using Coaxial TL setup

Subramaniam Saravana Sankar
Department of Security Engineering,
*Faculty of Applied Informatics,*
Tomas Bata University in Zlin
Zlin, Czechia
saravana_sankar@utb.cz

Stanislav Kovar
Department of Security Engineering,
*Faculty of Applied Informatics,*
Tomas Bata University in Zlin
Zlin, Czechia
skovar@utb.cz

Stanislav Gona
Department of Electronics and Measurement,
*Faculty of Applied Informatics,*
Tomas Bata University in Zlin
Zlin, Czechia
gona@utb.cz

Mahalingam Nainaragaram Ramasamy
Institute of Transport
*Faculty of Mechanical Engineering*
VSB-Technical University of Ostrava
Ostrava, Czech Republic
mahalingam.nainaragaram.ramasamy@vsb.cz

Ales Sliva
Institute of Transport
*Faculty of Mechanical Engineering*
VSB-Technical University of Ostrava
Ostrava, Czech Republic
ales.sliva@vsb.cz

***Abstract*—Conductive paints provide a low-temperature route to impart electromagnetic interference (EMI) shielding to additively manufactured polymers, but their dispersion stability after opening is rarely quantified. This work evaluates the time-dependent shielding effectiveness (SE) of a commercially sourced nickel-particle conductive paint applied to a 3D-printed PLA fixture designed for coaxial transmission-line measurements. Using the same paint bottle, samples were coated on Day 1, Day 7, and Day 15 and tested from 1–8 GHz. The mean SE over the band decreased from 44.6 dB on Day 1 to 28.6 dB on Day 15, demonstrating a rapid degradation. Particle spectral density (PSD) measurements showed an increased coarse fraction with aging, indicating particle agglomeration, while Scanning Electron Microscopy (SEM) revealed a heterogeneous Ni-rich particulate network prone to clustering. The SE spectra showed sharper features after aging, consistent with reduced coating uniformity and higher effective sheet resistance. The results emphasize dispersion aging as one of the key source of SE variability in GHz-band shielding coatings and motivate improved storage and re-dispersion research.**

## I. INTRODUCTION

Electromagnetic interference has become an increasingly critical concern as electronic systems grow denser, operate at higher clock rates. In sectors ranging from consumer to industrial, automotive, and aerospace, unintended coupling between radiating components, cables, and enclosures can degrade signal integrity, reduce sensitivity, and compromise electromagnetic compatibility (EMC). As a result, electromagnetic shielding remains a key mitigation strategy, particularly across the GHz regime where many modern applications operate. At the same time, design constraints such as lightweight construction, geometric complexity, rapid prototyping, and cost motivate the adoption of alternatives to traditional bulk-metal housings. [1]. A wide spectrum of shielding material classes has therefore been explored, including metals and metal laminates, carbon-based composites, intrinsically conductive polymers, and hybrid architectures that combine conductive networks with polymer matrices. Additive manufacturing further expands the design space by enabling efficient geometries that can be engineered for EMC and mechanical performance simultaneously [2]. However, many printed thermoplastics are electrically insulating, so practical implementations often rely on post-processing techniques such as electroplating/metallization [3] and Cu-Ni Cu–Ni metallized printed thermoplastics [4]; or the deposition of conductive coatings.

In this context, conductive paints and sprayable coatings provide a particularly attractive pathway because they are conformal, scalable, and compatible with temperature-sensitive polymer substrates. Recent studies in [5] and [6] reported metallic-microparticle composite paints and water-based conductive paint systems for EMI shielding. Binder-driven coating platforms also offer manufacturability advantages while enabling EMI shielding performance [7]. For additively manufactured parts, conductive spray coatings on architected vent/honeycomb structures have been demonstrated as a lightweight route to effective shielding in microwave bands [8].

Despite these benefits, conductive paint performance depends strongly on the formation and retention of a percolated conductive network. For nickel-filled systems, particle morphology and concentration affect interparticle contact density, tunnelling distances, and ultimately conductivity and SE [9]. A persistent practical challenge is dispersion stability over time: particle sedimentation and agglomeration can occur during storage and repeated bottle opening/handling, altering the effective particle size distribution. Shielding performance hinges on forming a percolated conductive network [10].

Reliable SE quantification is likewise essential for diagnosing such degradation mechanisms. EMI shielding can be measured using free-space methods, waveguide fixtures, reverberation chambers, or transmission-line approaches. Coaxial transmission-line fixtures, including ASTM D4935-style methods, are particularly advantageous for coated polymer samples because they provide a well-defined TEM excitation, require relatively small specimens [6]. Additionally, recent developments in coax measurements extends its capability toward the multi-GHz range [11].

This research work analyses a commercially procured nickel-particle conductive paint coated onto a 3D-printed PLA insert designed to fit a coaxial waveguide fixture for SE measurements from 1–8 GHz. Using the same paint container, samples were coated at three different time intervals to analyze the effects of ageing and agglomeration on SE. In

This project has received funding from the European Union’s Horizon Europe research and innovation program under the Marie Sklodowska-Curie grant agreement No. 101072881, UKRI, and Internal Grant Agency of Tomas Bata University under the project No.IGA/FAI/2026/005.

addition to broadband SE, the particle spectral density and compositional features were compared using SEM.

The remainder of this paper is structured as follows. Section - II presents the details of sample preparation. Section - III outlines the results and analysis. Section - IV concludes the paper.

## II. EXPERIMENTAL SETUP

### *A. Specimen Preparation*

In this study, a commercially available nickel-conductive paint (MG Chemicals 841WBU, as shown in Fig. 1a) is selected for sample preparation. For each painting day (Day 1, Day 7, and Day 15), 3 samples were prepared. The conductive nickel paint is applied to the 3D-printed coaxial fixture made from PLA, as shown in Fig. 1b.

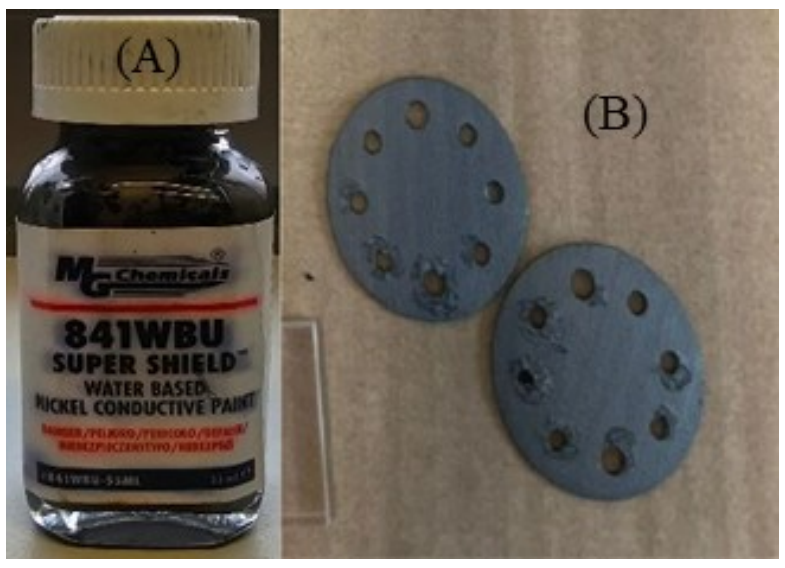

Fig. 1 (a) Nickel-Conductive Paint; (b) Coated PLA Samples.

### *B. Shielding Effectiveness Measurement*

The SE measurement in this study used a coaxial waveguide setup over the frequency range of 1-8 GHz, similar to the research reported in [12]. An illustration of the measurement setup is shown in Fig. 2.

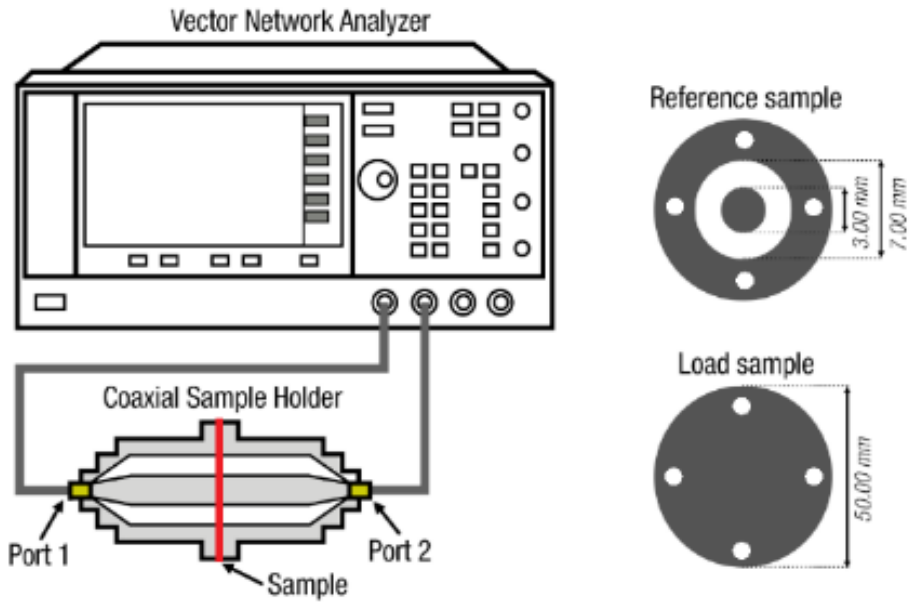

Fig. 2 Illustration of coaxial waveguide SE setup [13].

Fig. 3 shows the test instrument setup used in this study. For vector measurement, a ZVB20 VNA from Rohde & Schwarz was used. The coaxial waveguide was fabricated in-house and tested for use with the specified test frequency range of this study. For each measurement day, 3 samples were measured, and the results were averaged.

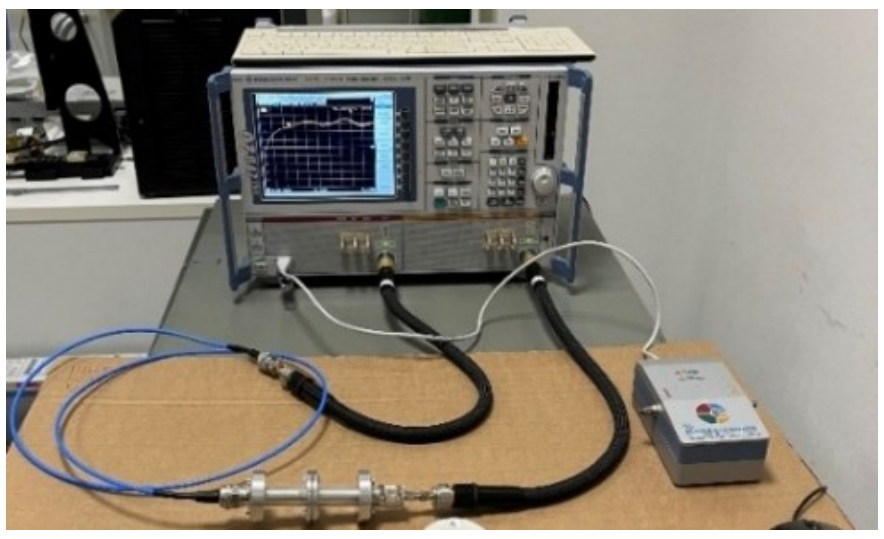

Fig. 3 VNA and coax waveguide test setup.

### *C. Particle Size Distribution*

PSD of the Nickel paints was measured with the help of Bettersizer 2600 BT-802, as shown in Fig. 4. This instrument is equipped with the standard automatic wet dispersion unit with which measurements were performed for Day 1, Day 7, and Day 15. The droplets of nickel paint sample were introduced into the dispersion unit using a pipette. The dispersion unit has a built-in ultrasonic stirrer that breaks up less persistent lumping due to handling and the like. Thus, the PSD only measures persistent change in agglomeration. Table 1 presents key parameters for the PSD instrument setup.

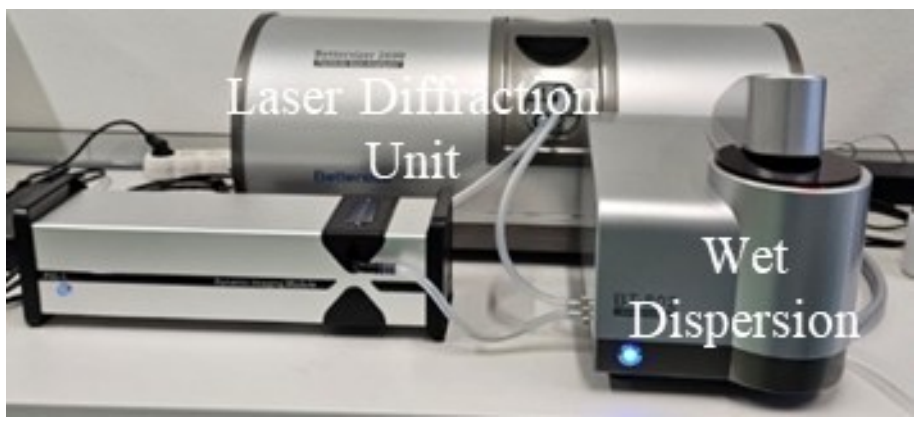

Fig. 4 PSD measurement system.

Table 1 PSD instrument setup parameters.

| **Parameters** | **On all Days** |
| --- | --- |
| Dispersant | Water |
| Stirring speed (RPM) | 1200 |
| Particle refractive index (RI) | 1.8 |
| Medium refractive index (RI) | 1.333 |
| Particle aspect ratio (AR) | 0.5 |

## III. RESULTS AND ANALYSIS

### *A. Shielding Effectiveness degradation with paint aging*

The SE frequency response, as shown in Fig. 5, indicates that the SE reduction due to aging is broadband. The Day 1 curve exhibits relatively high SE across the entire band with peaks in the frequency range of about 6 to 7 GHz. In contrast, Day 7 and Day 15 curves are closer together but at substantially lower SE levels of approximately 30 dB, compared to Day 1. Thus, indicating a substantial loss in shielding performance through Day 1 to Day 15 aging effects. Additionally, the Day 7 and Day 15 SE curves show resonances, such as peaks, particularly near 2.3 GHz and 5.4 GHz, which could suggest that, after aging, there is an increase in field penetration and stronger sensitivity when the coating becomes less uniformly conductive or more spatially heterogeneous.

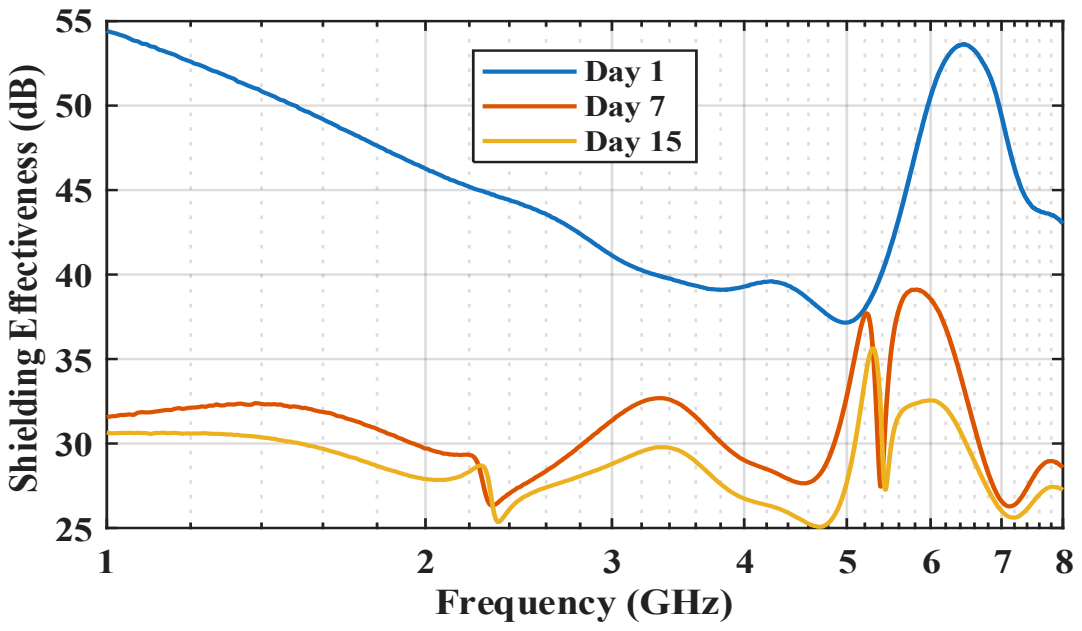

Fig. 5 SE between different coating and fabrication days.

The Fig. 6 shows the overall band-average SE as a function of painting aging day. It can be observed that a clear monotonic decline in SE is observed: the average SE decreases from about 45 dB on Day 1 to 31 dB on Day 15, and further SE decreases to 28 dB on Day 15. The reduction is most pronounced after Day 1, with the dominant loss occurring between Day 1 and Day 7, followed by a smaller incremental decrease from Day 7 to Day 15. This temporal behavior can be attributed to the dispersion mechanism, in which the most significant changes occur after initial handling of the paint due to settling, flocculation, and related processes. while subsequent changes proceed more slowly.

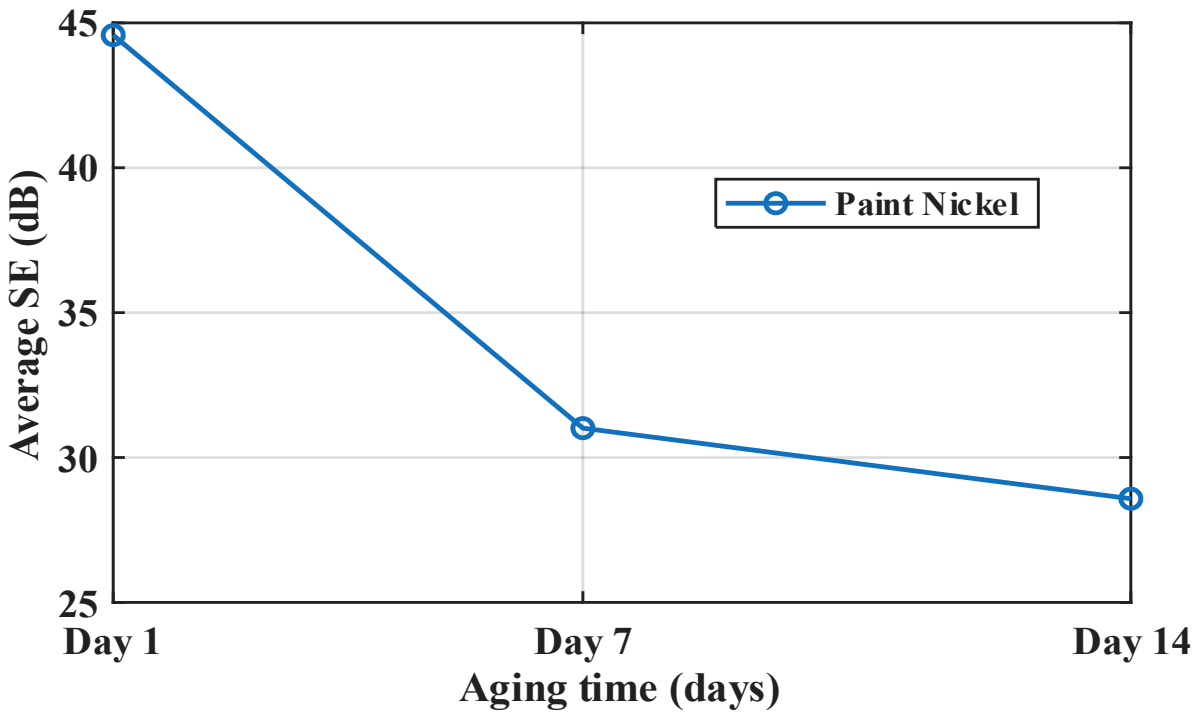

Fig. 6 Average SE with respect to aging days.

To provide a concise view of frequency dependence in the aging effect, Fig. 7 shows the change in SE between Day 1 and Day 15. It can be seen that the magnitude of SE degradation varies significantly with frequency: the loss is largest near 6.5 GHz, while the smallest loss occurs near 5 GHz. This non-uniformity further supports the idea that aging affects not only the overall conductivity level but also the effective uniformity/continuity of the conductive network, thereby altering how the coating interacts.

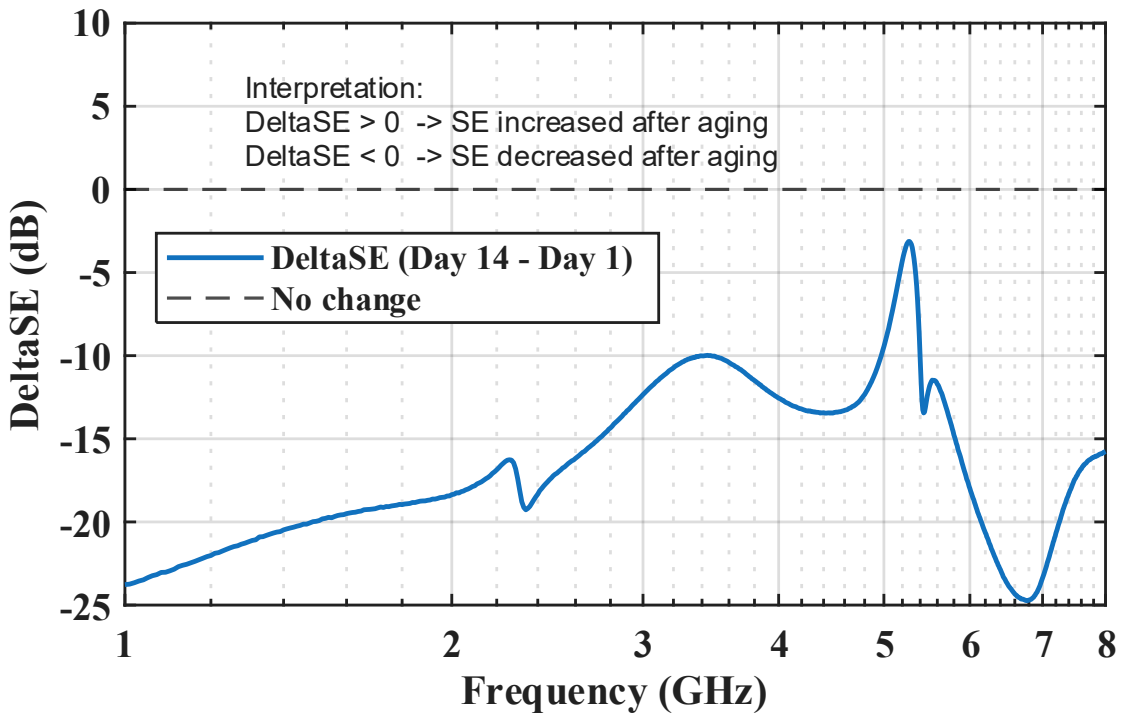

Fig. 7 Change in SE with respect to frequency.

## *B. Particle spectral density analysis*

The wet PSD results and volumetric distribution are shown in the Fig. 8 to Fig. 10. It is noted that even though the particle size distribution is a small volume fraction, it is highly consequential for coating formation, i.e., agglomerates are effective “defect generators,” promoting roughness, binder-rich gaps, and nonuniform packing, all of which reduce effective conductive network efficiency. Additionally, it can be seen that the minor agglomeration tends to gets shifted to the larger size as the day progresses.

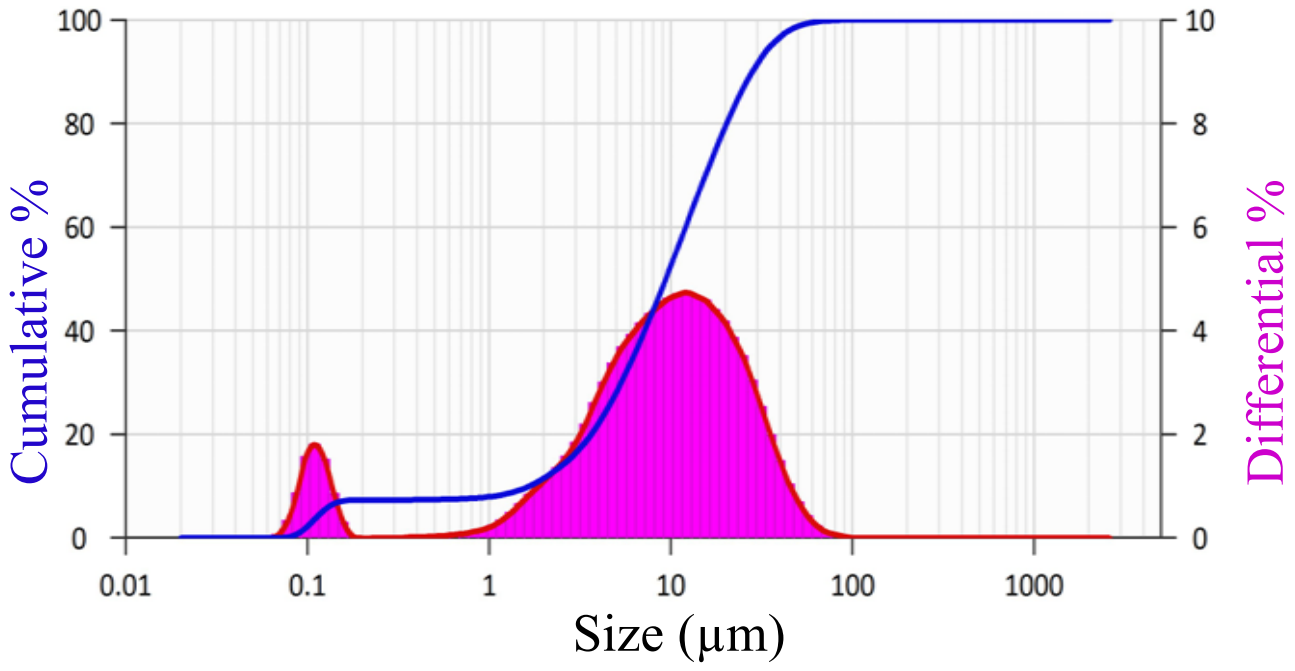

Fig. 8 Particle size distribution for Day 1.

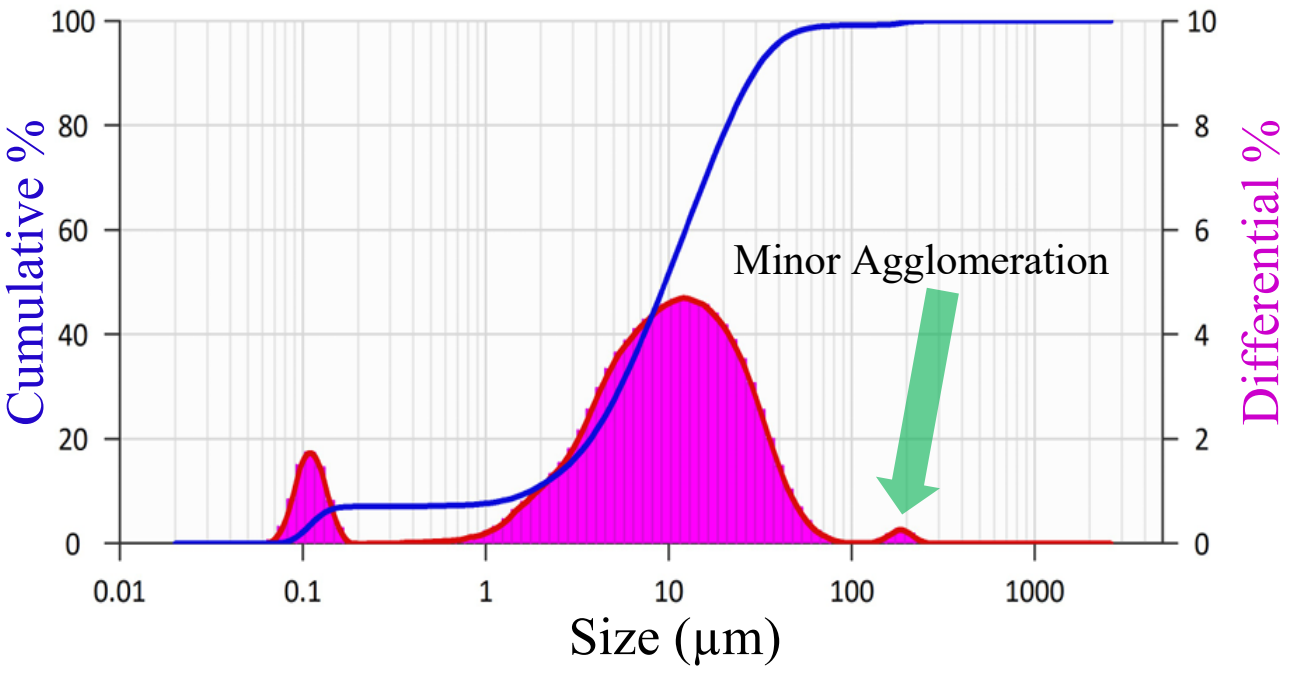

Fig. 9 Particle size distribution for Day 7.

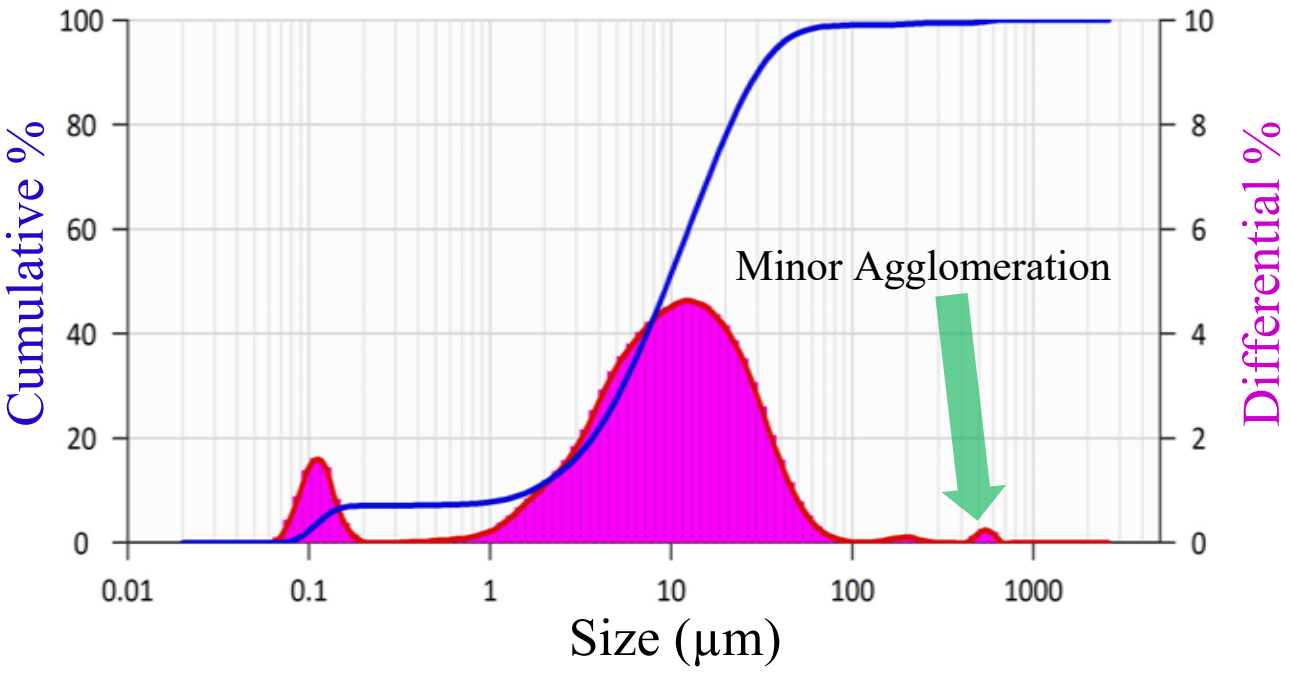

Fig. 10 Particle size distribution for Day 15.

And the overall distribution from as shown in Table 2 suggest that the span of the larger particle sizes within the samples modestly increases with aging time.

Table 2 Overall metrics on particle size distribution.

| Metric | Day 1 | Day 7 | Day 15 |
| --- | --- | --- | --- |
| $D_{90}(\mu m)$ | 28.06 | 29.04 | 29.91 |
| $D_{50}(\mu m)$ | 9.330 | 9.525 | 9.598 |
| $D_{10}(\mu m)$ | 1.653 | 1.730 | 1.673 |
| Span $(\mu m)$ | 2.831 | 2.867 | 2.942 |
| SSA $(m^2/kg)$ | 1829 | 1775 | 1786 |
| < 45 µm | 98.01 % | 97.15 % | 96.65 % |

Fig. 11 and Fig. 12 show the SEM micrographs of the nickel paint at 300x and 1000x, respectively. SEM micrographs of the freshly opened bottle show that, at both magnifications, the material exhibits a heterogeneous, multiscale structure consisting of irregular particles, plate- or flake-like features, and clusters. The microstructure is not consistent with a monodisperse particulate; rather, it displays frequent clustered assemblies at the several-micrometer to a few tens of micrometer scale. The SEM therefore supports the interpretation that the dispersion may be intrinsically prone to clustering, which can become more pronounced with storage and aging.

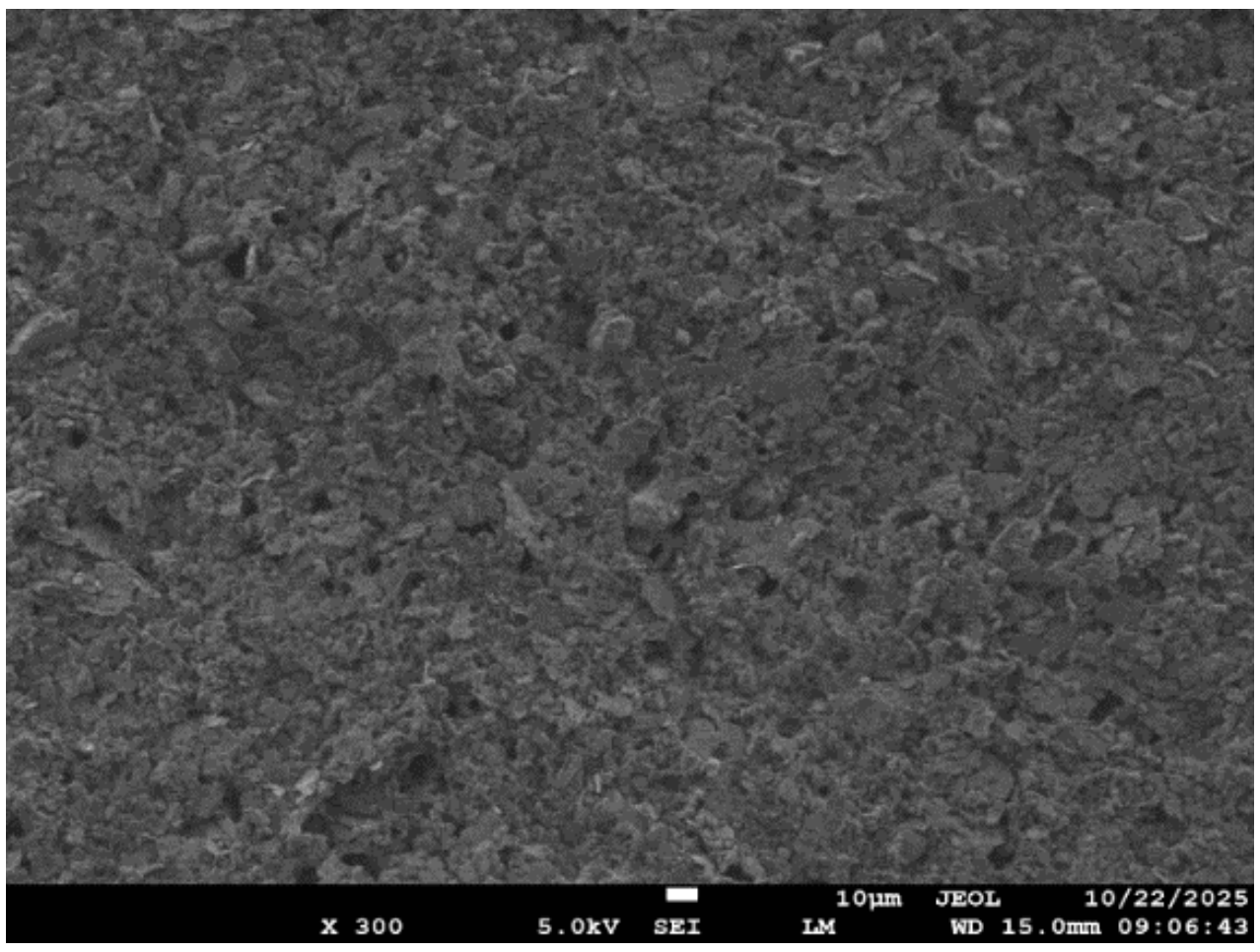

Fig. 11 SEM for Nickel paint droplets at 300x magnification.

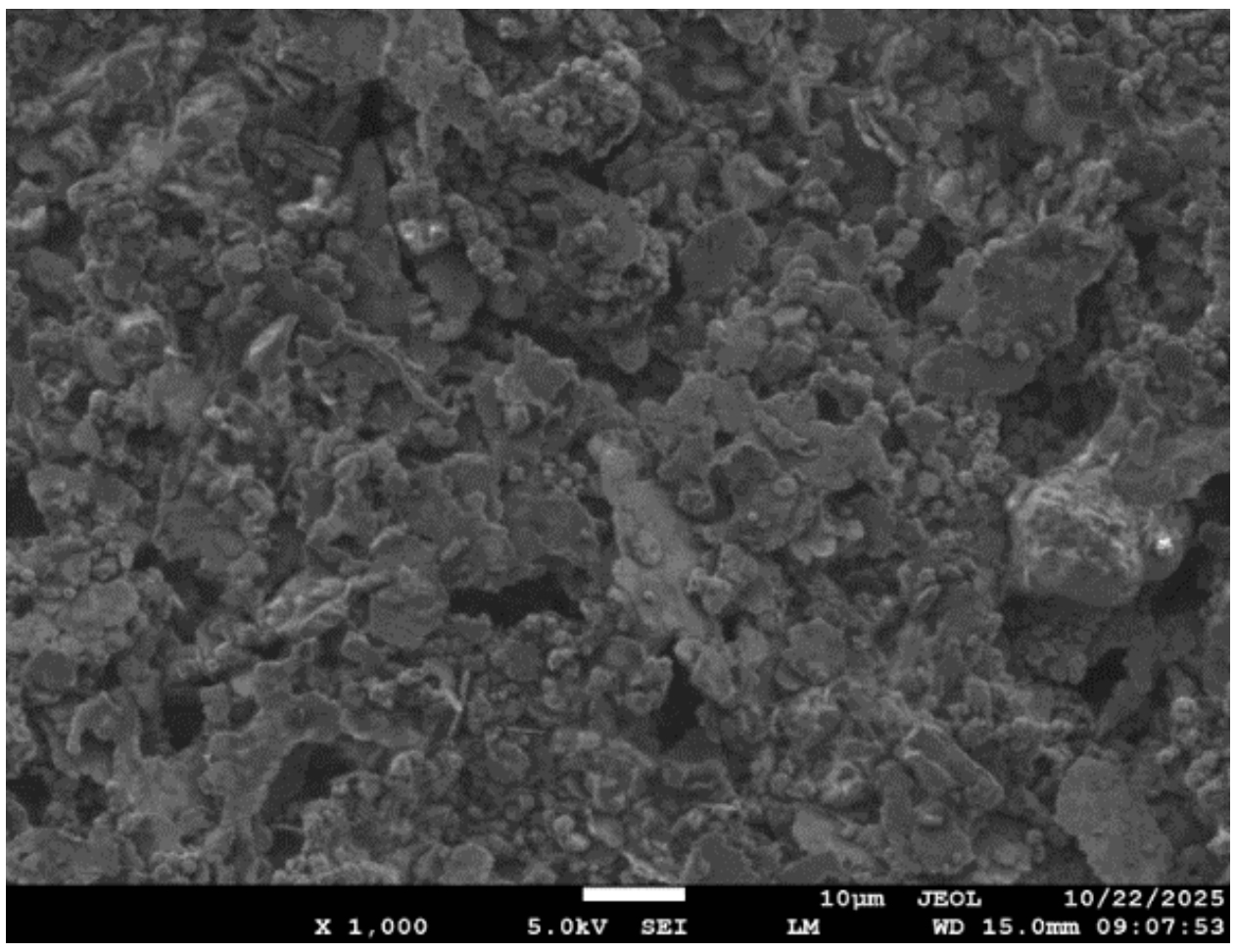

Fig. 12 SEM for Nickel paint droplets at 1000x magnification.

## IV. Conclusion

The combined electromagnetic and particle-scale characterization indicates that the observed SE degradation primarily reflects a loss of effective conductive network continuity rather than a small change in median particle size alone. Mechanistically, increased agglomeration reduces the ability of the deposited coating to form a dense, percolated pathway of Ni-to-Ni contacts over the sample area. Large clusters can create local conductive islands separated by less-conductive binder domains, increasing effective sheet-like resistance and enabling electromagnetic leakage paths that reduce shielding. This interpretation is consistent with the broadband SE reduction and the minor-to-coarse growth of agglomeration, as quantified by PSD.